# Cryogenic subthreshold spectroscopy of defect states in monolayer $MoS_2$ transistors

A. Bethke[1], J. Xie[1], U. Celano[1], S. Tongay[2], I. Sanchez Esqueda[1*]

[1] Electrical, Computer and Energy Engineering, Arizona State University, Tempe, AZ 85281, USA
[2] School for Engineering of Matter, Transport, and Energy, Tempe, AZ 85287, USA

[*]Corresponding author: isesqueda@asu.edu

**Defect critically limit two-dimensional transistors, yet their energetic distribution near the band edge remains difficult to resolve electrically. Here we introduce cryogenic subthreshold spectroscopy as an *in situ*, device-level approach to probe defect states directly within functional monolayer $MoS_2$ transistors with scaled gate dielectrics and nanoscale channel geometries. Measurements from 300 to 7 K reveal subthreshold swing saturation and reproducible spectral features that emerge only at cryogenic temperatures. A self-consistent electrostatic transport model shows that disorder-induced band tail states extend the Fermi level range accessible through measurable current, while thermal-window narrowing at low temperature provides increased energy resolution. Combining these effects enables measured subthreshold characteristics to be mapped onto an energy-resolved defect-state spectrum referenced to the $MoS_2$ conduction-band edge. At 7 K, distinct defect features are resolved with an integrated electrically active defect density of approximately $6 \times 10^{12}$ $cm^{-2}$. Our results establish cryogenic subthreshold spectroscopy as an electrical approach for resolving the defect landscape governing scaled two-dimensional transistors.**

Cryogenic electronics are becoming increasingly important for quantum computing, high-performance computing, and space technologies, creating a need for electronic devices that maintain predictable operation across wide temperature ranges[1–5]. Atomically thin semiconductors offer strong electrostatic control and compatibility with aggressively scaled gate dielectrics, making them attractive for such emerging electronic systems[6–10]. However, their cryogenic characteristics remain strongly influenced by defects and structural disorder within the semiconductor, at the interfaces, and in the surrounding dielectrics. These states can alter carrier transport, electrostatics, and device variability, particularly near the band edges that govern transistor switching. Understanding their energetic distribution is therefore important for both advancing cryogenic two-dimensional (2D) electronics and improving the performance and reliability of scaled 2D transistors more broadly.

Electrical characterization of defect states in MOS transistors commonly relies on capacitance-voltage and conductance techniques, often requiring dedicated capacitor test structures[11,12], while transistor-based approaches such as subthreshold-swing (SS) analysis provide a direct means of assessing defect-induced effects in the device itself. Conventional SS analysis can be used to infer an effective interface-trap density assuming thermal subthreshold scaling[13,14]. This description becomes increasingly inadequate at cryogenic temperatures, where SS can depart substantially from thermal scaling and approach a finite limit (i.e., SS saturation). Disorder-induced band-tail states introduce a nonthermal energy scale for subthreshold transport[15–17], while localized defect states modify the channel electrostatics[18–22], making conventional SS-based trap extraction increasingly difficult to interpret at cryogenic temperatures. Rather than representing only a limitation, however, these departures from thermal behavior can contain information about the underlying energy-dependent defect landscape that is largely obscured at higher temperatures. Here, we show that subthreshold response of the transistor itself can be used to access this information with increased energy resolution at cryogenic temperatures. As temperature decreases, narrowing of the Fermi thermal window[23] increases sensitivity to fine structure in the energy-dependent defect-state distribution. However, energy resolution alone is insufficient: we also require the Fermi level to traverse a sufficiently broad energy range while the transistor current remains experimentally measurable. In the absence of band-tail states, the abrupt conduction-band edge limits the range of Fermi-level energies that can be traversed. However, disorder-induced broadening of the conduction-band edge extends this range, allowing a substantially wider energy window, as reproduced by our self-consistent device model incorporating both band-tail states and localized defects. Band-tail transport and thermal-window narrowing therefore provide complementary energy range and energy resolution, respectively, enabling the subthreshold response of the transistor to resolve defect states near the conduction-band edge. We refer to this approach as cryogenic subthreshold spectroscopy (CSS), in which the measured subthreshold swing is mapped onto an energy-resolved defect-state response using a calibrated electrostatic-transport model.

Here, we investigate monolayer $MoS_2$ field-effect transistors (FETs) with scaled equivalent oxide thicknesses (EOT) down to approximately 1.2 nm from 300 to 7 K and introduce CSS as an electrical approach for resolving their defect-state landscape. Cryogenic measurements reveal SS saturation and reproducible subthreshold features that emerge as the thermal energy window narrows. The calibrated electrostatic-transport model establishes the mapping between drain current and Fermi-level position and provides the reference response needed to extract an energy-resolved defect-state spectrum from measured SS. At 7 K, CSS resolves distinct defect features approaching the $MoS_2$ conduction-band edge, with an integrated electrically active defect density of approximately $6×10^{12}$ $cm^{-2}$. These results demonstrate that the subthreshold response of a scaled transistor can serve as an energy-resolved electrical probe of its defect landscape, transforming cryogenic deviations from ideal transistor behavior into a spectroscopic tool for identifying the defects that ultimately limit device performance.

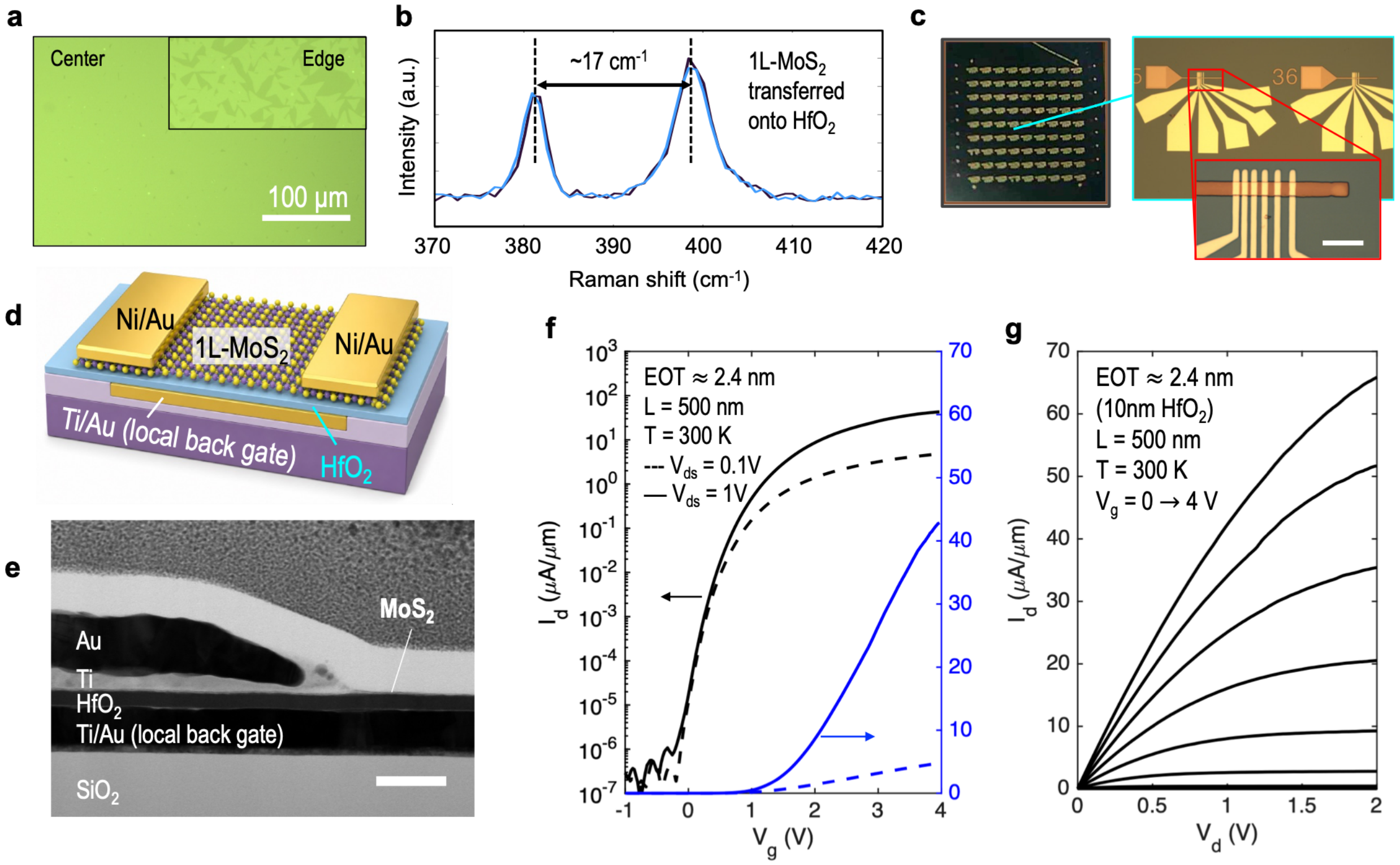

**Fig. 1. Fabrication and characterization of local back gate (LBG) $MoS_2$ field-effect transistors (FETs). (a)** CVD-grown monolayer $MoS_2$ was transferred from sapphire (growth substrate). Optical images show a continuous film near the center of the sample and flakes (inset) towards the edge. **(b)** Raman spectra of monolayer $MoS_2$ after transfer onto Si/$SiO_2$ substrates with pre-patterned LBG stack (Ti/Au/$HfO_2$). **(c)** Micrograph of the chip with various $MoS_2$ FET test structures and magnified view of a transfer-length method (TLM) test structure and the active region. Scale bar is 20 μm **(d),(e)** Schematic of the MoS2 LBG test structure and transmission electron microscope (TEM) cross-sectional image. Scale bar is 20 nm. **(f)** Typical drain current vs gate voltage ($I_d$-$V_g$) characteristics at room temperature shown in both a logarithmic (left y-axis) and linear scale (right y-axis) for drain-to-source bias of $V_{ds}$ = 1.0 V and 100 mV. **(g)** Typical drain current vs drain voltage ($I_d$-$V_d$) characteristics at room temperature for $V_g$ = 0 up to 4 V in steps of 0.5 V.

## Cryogenic transport in scaled $MoS_2$ transistors

We fabricated local-back-gated FETs from CVD-grown monolayer $MoS_2$ films. Optical microscopy reveals a continuous film near the center of the growth substrate and discrete $MoS_2$ domains towards its edges (Fig. 1a). The films were transferred onto substrates containing pre-patterned Ti/Au/$HfO_2$ local-gate stacks using a polymer-assisted process, with post-transfer Raman spectroscopy showing characteristics peak separation consistent with monolayer $MoS_2$ (Fig. 1b)[24]. Devices with varying channel lengths were subsequently defined by patterning and deposition of the source and drain contacts, enabling transfer-length-method (TLM) characterization (Fig. 1c)[25,26]. See Methods for detailed description of device fabrication. The resulting local-back-gated device architecture is illustrated schematically in Fig. 1d, while cross-sectional transmission electron microscopy (TEM) resolves the $MoS_2$ channel, $HfO_2$ gate stack, and contacts (Fig. 1e). Representative room-temperature transfer and output characteristics demonstrate well-behaved transistor operation across the investigated bias range (Fig. 1f,g). These devices provide a common platform for examining the interplay between gate-dielectric scaling, carrier transport and subthreshold behavior from room to cryogenic temperatures. Additional Raman spectroscopy results, schematics of device processing steps, device cross-sectional images, and current-voltage characteristics are provided in the Supplementary Information (Supplementary Fig. S1-S4).

Establishing the low-temperature behavior of $MoS_2$ FETs requires identifying how the fundamental transport parameters governing device performance evolve from room temperature into the cryogenic regime. Previous low-temperature studies have provided important insight into intrinsic $MoS_2$ transport through Hall[27], multi-terminal[28], and magnetotransport[29] measurements, while other studies have demonstrated cryogenic transistor operation in predominantly exfoliated, unscaled devices without detailed transport analysis[30]. Importantly, separating intrinsic channel transport from contact effects is essential for determining how carrier mobility and the dominant scattering mechanisms evolve with temperature, sheet carrier density ($n_s$) and gate-dielectric scaling. We therefore performed temperature-dependent TLM measurements on devices with EOT ≈ 2.4 nm and 1.2 nm. Figure 2a shows representative transfer characteristics for an EOT ≈ 2.4 nm device measured from 300 to 8 K at $V_{ds}$ = 0.1 V. The width-normalized total resistance exhibits a linear dependence on channel length at both 300 and 8 K (Fig. 2b,c), enabling independent extraction of contact resistance and channel mobility. The extracted mobility exhibits pronounced carrier-density and temperature dependences, with both becoming substantially stronger as the gate dielectric is scaled from EOT ≈ 2.4 nm to ≈ 1.2 nm (Fig. 2d,e).

The strong dependence of mobility on both $n_s$ and EOT highlights the role of electrostatic screening in determining transport in scaled $MoS_2$ FETs. Charged impurities and defects within the channel and surrounding dielectric environment produce long-range Coulomb potentials that can strongly limit mobility, particularly at low carrier density[31,32]. Increasing $n_s$ enhances screening of these potentials by mobile carriers, producing the observed increase in mobility (Fig. 2d,e)[33]. Reducing EOT can further enhance electrostatic screening through the increased proximity of the conducting gate, suppressing long-range Coulomb potentials. The combined effects of carrier and gate screening therefore provides a consistent explanation for the progressive increase in mobility with increasing $n_s$ and reduced EOT.

The influence of this screening is also reflected in the temperature dependence of mobility. As the relatively weakly temperature-dependent Coulomb contribution is progressively suppressed, temperature-dependent scattering becomes more apparent, resulting in a stronger variation of mobility with temperature[33,34]. Consistent with this picture, the EOT ≈ 1.2 nm devices exhibit an approximate $\mu \sim T^{-\gamma}$ dependence, with $\gamma$ increasing from approximately 0.43 to 0.86 with increasing $n_s$ (Fig. 2f), while the extracted $\gamma$ increases systematically with both carrier density and EOT scaling (Fig. 2g). This type of power-law temperature dependence is characteristics of the increasing contribution of phonon scattering to $MoS_2$ transport[35]. At cryogenic temperatures, Coulomb scattering can nevertheless remain an important limitation[27,31]. Enhanced carrier and gate screening therefore manifests directly as higher low-temperature mobility. Gate-stack scaling thus modifies both the magnitude and temperature dependence of mobility by changing the relative contributions of competing scattering mechanisms across the full temperature range.

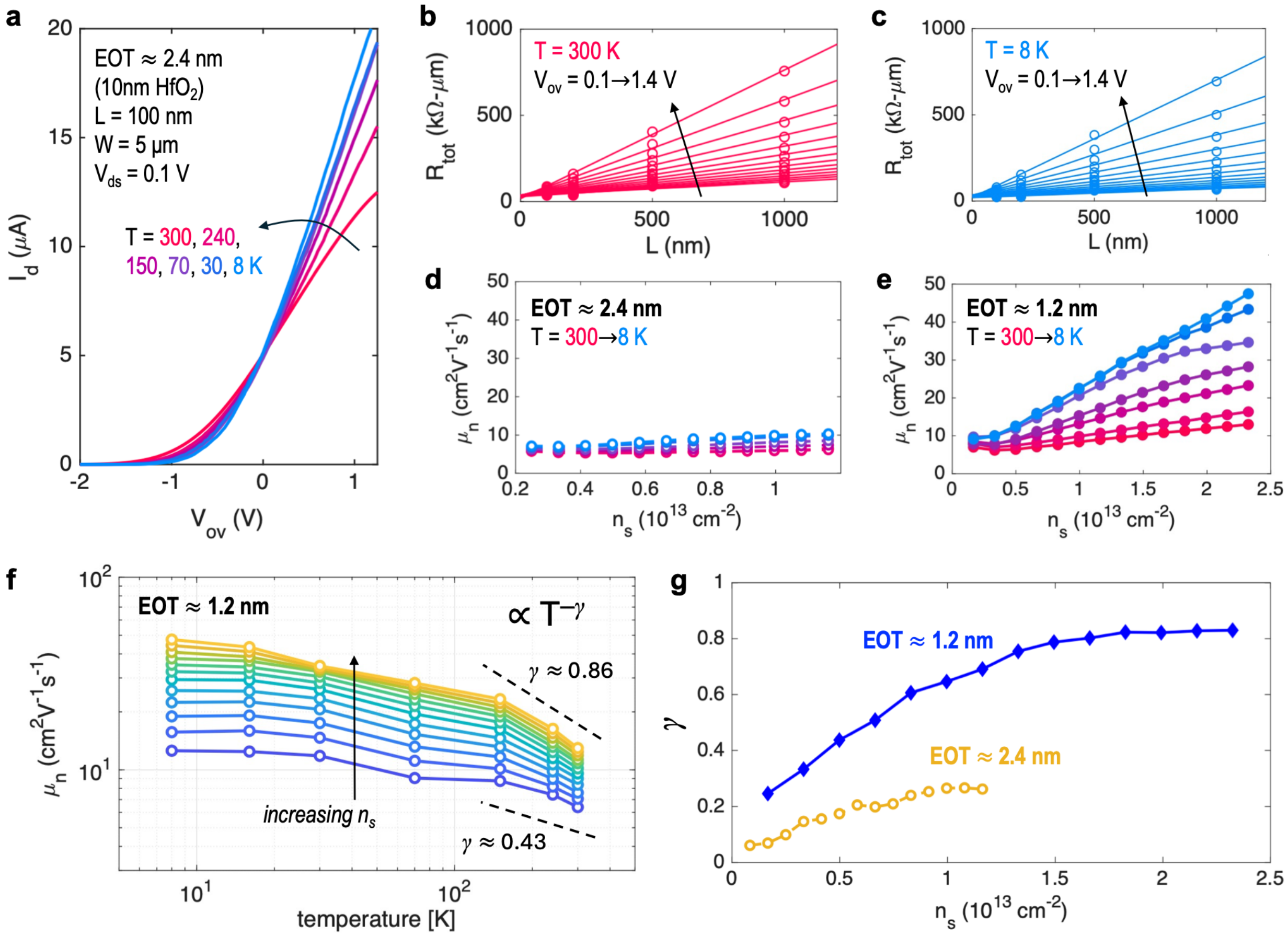

**Fig. 2. Cryogenic carrier transport in monolayer $MoS_2$ FETs with scaled EOT. (a)** Transfer characteristics ($I_d$-$V_g$) of a representative $MoS_2$ FET with equivalent oxide thickness (EOT) ≈ 2.4 nm (10 nm $HfO_2$) measured from 300 K down to 8 K with $V_{ds}$ = 0.1 V. **(b),(c)** Width-normalized total resistance ($R_{tot}$) versus channel length (L) at 300 K and 8 K respectively for different gate overdrive voltage ($V_{ov}$), enabling TLM extraction of channel transport parameters (contact resistance and channel electron mobility). **(d),(e)** Extracted electron mobility ($\mu_n$) versus sheet carrier density ($n_s$) for FETs with EOT ≈ 2.4 nm and EOT ≈ 1.2 nm (5 nm $HfO_2$), respectively. The stronger $n_s$ and temperature dependence of $\mu_n$ at smaller EOT is consistent with enhanced screening of Coulomb scattering by both mobile carriers and the nearby gate, revealing an increasingly dominant temperature-dependent scattering contribution. **(f)** Temperature dependence of mobility for EOT ≈ 1.2 FETs at increasing $n_s$. As Coulomb scattering is progressively screened a stronger temperature dependence emerges, with $\mu_n \propto T^{-\gamma}$ and $\gamma$ increasing from approximately 0.43 to 0.86. **(g)** Extracted $\gamma$ vs $n_s$ for both EOTs, showing that reduced EOT and increasing carrier density progressively reveal the temperature-dependent contribution to carrier scattering.

## Subthreshold behavior at cryogenic temperatures

The subthreshold regime provides a sensitive probe of the electrostatics and defect-related states governing transistor switching, and its temperature dependence becomes particularly informative under cryogenic operation. In an ideal thermal limit, the FET subthreshold swing (SS) decreases linearly with temperature, and departures from this behavior indicate additional contributions to the subthreshold response. Band-tail states associated with structural disorder, spatial fluctuations and interactions with the surrounding dielectric environment have previously been observed and theoretically investigated in monolayer TMDs[36–38]. By introducing a finite energetic broadening of the band edge that persists as temperature is reduced, these states can substantially modify transistor turn-on and contribute to the saturation of SS at cryogenic temperatures[15]. Fig. 3a shows the transfer characteristics of a representative $MoS_2$ FET with EOT ≈ 1.2 nm from 300 K down to 8 K. Current-voltage characteristics from a large set of devices at both 300 K and 8 K for both EOTs are provided in Supplementary Fig. S5. The SS continuously improves as temperature is reduced, reaching a minimum of approximately 35 mV/dec, but remains clearly above the thermal limit at cryogenic temperatures. This same behavior is observed for both EOT ≈ 2.4 nm and EOT ≈1.2 nm (Fig. 3b). Reducing EOT brings both the magnitude and temperature dependence of SS closer to the thermal limit, consistent with stronger electrostatic coupling between gate and channel. Nonetheless, a finite SS floor persists for both EOTs at low temperature (i.e., SS saturates at cryogenic temperatures). Within the conventional thermal description, SS is given by $\mathrm{SS} = \ln(10)(k_B T/q)(1 + qD_{it}/C_{ox})$, allowing an effective interface-tarp density to be inferred from measured SS[13,14]. Applying this relation to the present devices yields the apparent $D_{it}^{app}$ shown in Fig. 3c. As SS approaches a finite value at low temperatures, the extracted apparent trap density exhibits an approximately (1/T)-like increase. Rather than representing a physical increase in trap density, this behavior demonstrates the breakdown of conventional thermal SS-based trap extraction once disorder-induced band-edge broadening contributes appreciably to the subthreshold response.

Closer examination of the cryogenic transfer characteristics reveals additional structure beyond the overall SS saturation. At low temperature, distinct features emerge in SS over localized ranges of drain current (Fig. 3d). The position, magnitude and number of these features vary among devices, consistent with device-to-device variations in the energetic distribution and density of electrically active defects. This behavior indicates that the subthreshold response cannot be described by a uniform defect-state distribution alone. As the Fermi thermal window narrows with decreasing temperature, the transistor becomes increasingly sensitive to variations in the density of electronic states over progressively smaller energy intervals, such that an energy-dependent distribution of localized states can manifest as distinct structure in measured SS. We therefore consider a physical picture in which the 2D conduction-band density of states coexists with disorder-induced band-tail states and localized defect states associated with the $MoS_2$ channel, $MoS_2/HfO_2$ interface and surrounding dielectric environment (Fig. 3e). Possible microscopic origins of these localized defect states include intrinsic or process-induced defects such as sulfur vacancies in $MoS_2$, oxygen-vacancy-related states in $HfO_2$, and defects at the $MoS_2/HfO_2$ interface[39–41], although their specific atomic origins are not assigned here. Band-tail states associated with spatial variations of the local band edge can arise from substrate or dielectric disorder, surface roughness and strain inhomogeneity, as previously observed and theorized in monolayer TMDs[36–38]. The band-tail states broaden the conduction band edge ($E_C$) allowing measurable channel transport to persist as Fermi-level extends below the nominal $E_C$ (even at very low-temperature), whereas localized defect states contribute charge that modifies the channel electrostatics without directly contributing to mobile current. This distinction provides the basis for separating the effects of disorder-induced band tails and localized defects in our model calculations.

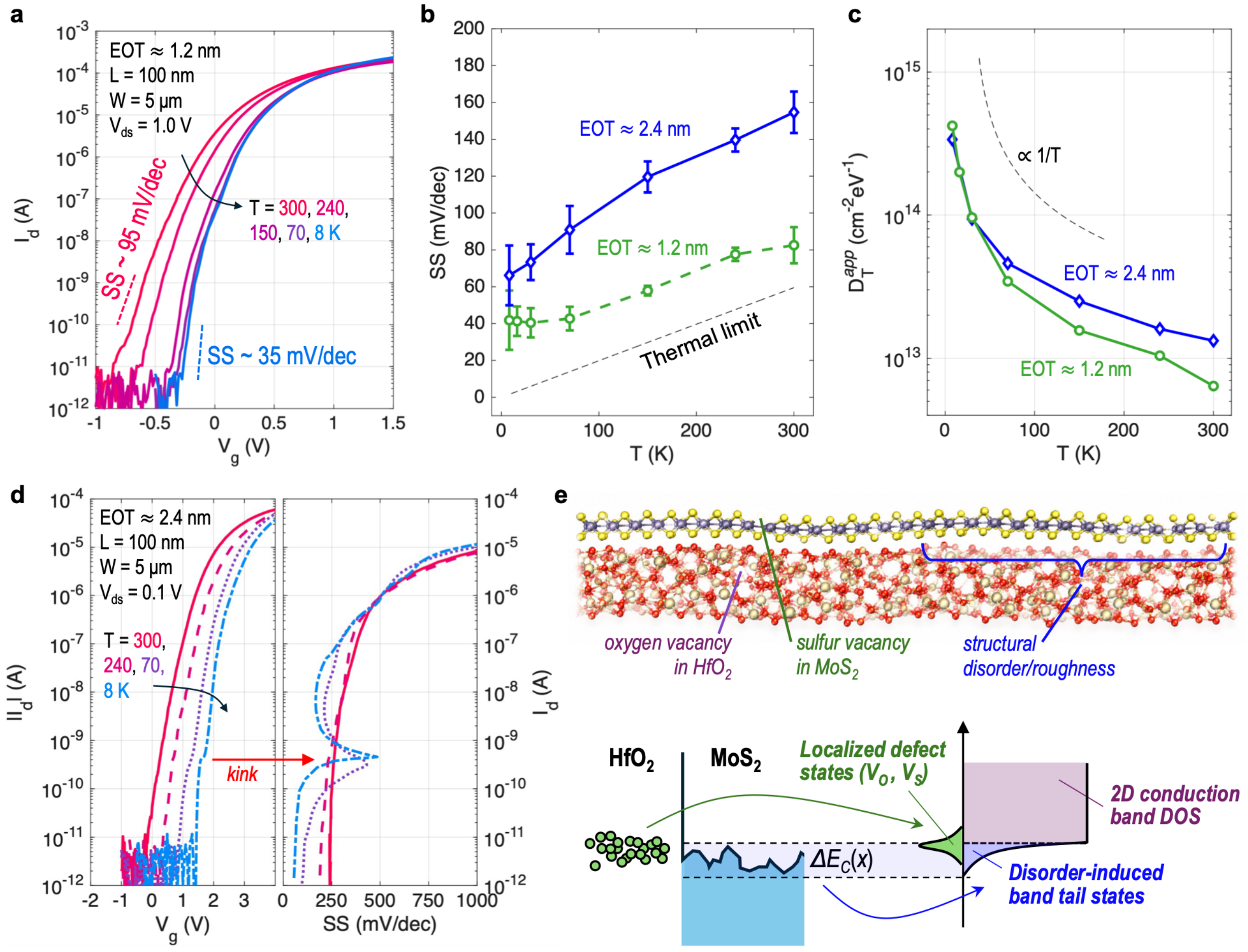

**Fig. 3. Cryogenic subthreshold transport governed by localized and band-tail states in monolayer $MoS_2$ FETs.** **(a)** Transfer characteristics of a representative $MoS_2$ FET with EOT ≈ 1.2 nm measured from 300 to 8 K, showing continued improvement of subthreshold swing (SS) with decreasing temperature and a minimum SS ≈ 35 mV/dec. **(b)** Temperature dependence of SS for EOT ≈ 2.4 nm and EOT ≈ 1.2 nm, showing that reduced EOT brings both the magnitude and temperature dependence of SS closer to the thermal limit, while a finite SS floor persists at cryogenic temperatures, indicating SS saturation. Symbols represent the mean and error bars indicate the standard deviation across > 5 devices. **(c)** “Apparent” interface trap density ($D_T^{app}$), obtained from a naïve application of the conventional SS-based extraction. Although not generally applicable at cryogenic temperatures, the resulting (1/T)-like dependence is characteristic of a finite, nonthermal SS limit and reflects the breakdown of the conventional thermal model, rather than a physical increase in trap density. **(d)** Transfer characteristics and corresponding SS vs $I_d$ characteristics revealing a low-temperature SS peak associated with an energy-dependent distribution of localized defect states resolved as the thermal energy window narrows. **(e)** Schematic illustration of representative defects and structural disorder in the MoS2/HfO2 system and corresponding energy-band picture, where localized defect and disorder-induced band-tail states coexist with the 2D conduction-band density of states and modify cryogenic subthreshold behavior.

## Band-tail and defect-state contributions to cryogenic subthreshold behavior

To understand the distinct roles of band-tail and localized defect states in the cryogenic subthreshold response of $MoS_2$ FETs, we developed a self-consistent electrostatic-transport model that explicitly incorporates their contributions to charge and current (Fig. 4a). The mobile density of states $D_M(E)$ comprises the 2D conduction-band density of states, $D_{2D}(E)$, and an exponential disorder-induced band-tail distribution, $D_{BTS}(E)$, extending below the conduction band edge. The corresponding mobile sheet carrier density is obtained from $n_s(\psi) = \int D_M(E) f(E, \psi) dE$. Localized defects are described separately by an energy-dependent distribution $D_T(E)$, with occupied density $n_T(\psi) = \int D_T(E) f(E, \psi) dE$. In contrast to the band-tail population, these localized defects are assumed to contribute charge to the channel electrostatics without directly contributing to mobile current. The surface potential is determined self-consistently from $V_G - V_{FB} = \psi + q(n_s + n_T)/C_{ox}$ (see Fig. 4a), and the resulting mobile charge is integrated along the channel to calculate drain-to-source current (see Methods). This formulation therefore separates disorder-induced broadening of the mobile band edge from the electrostatic response of localized defect states.

The different roles of band-tail states and localized defect states lead to distinct temperature-dependent signatures in SS. Band-tail states broaden the otherwise abrupt 2D conduction band edge and allow measurable current to persist while $E_F$ remains below $E_C$, substantially extending the range of Fermi-level energies traversed over the experimentally accessible subthreshold-current window (Fig. 4b). This disorder-induced broadening of the band edge also prevents SS from continuing to decrease with temperature, producing a finite SS floor as the thermal energy becomes small relative to the characteristic width of the band tail (Fig. 4c). By contrast, a uniform distribution of localized defect states primarily increases SS through electrostatic coupling while largely preserving conventional thermal scaling. Therefore, calculations including both contributions retain thermal scaling at higher temperatures (degraded due to defect-state electrostatic coupling), while the band-tail contribution becomes apparent at low temperatures through the departure from thermal scaling and eventual saturation of SS. Model calculations isolating the individual contributions of the 2D DOS, band-tail states and uniform defect states are provided in Supplementary Fig. S6.

The extended Fermi-level range enabled by band-tail transport becomes particularly useful at cryogenic temperatures, where narrowing of the Fermi thermal window provides increased sensitivity to the energetic distribution of localized defect states. Fig. 4d shows the narrowing of the Fermi thermal window $-\partial f/\partial E$ around $E_F$ as temperature is reduced. Consequently, the electrostatic response of a defect distribution $D_T(E)$ is thermally averaged over a broad energy range at room temperature, whereas at cryogenic temperatures the narrower thermal window enables the defect distribution to be probed with substantially higher energy resolution. We illustrate this effect using a nonuniform $D_T(E)$ comprising a smooth background and localized defect distributions near the conduction band edge (Fig. 4e). The background represents a broad distribution of electrically active states that may originate from defects within the $MoS_2$ channel, at the $MoS_2/HfO_2$ interface and within the surrounding dielectric, whereas the localized components represent narrower defect populations distributed at specific energies. At room temperature, the localized features in $D_T(E)$ are strongly thermally averaged and therefore not readily resolved in SS. At 8 K, narrowing of the thermal window substantially reduces thermal averaging, allowing variations in $D_T(E)$ to produce localized features in SS as the corresponding defect energies are traversed by $E_F$. Using the same band-tail and defect-state distributions at both temperatures, the model qualitatively reproduces the smooth SS response at 300 K and the emergence of pronounced structure at 8 K observed experimentally (Fig. 4f). Together, the extended energy range provided by band-tail transport and the increased energy resolution provided by cryogenic operation establish the physical basis for extracting energy-dependent defect-state distributions from the measured subthreshold response.

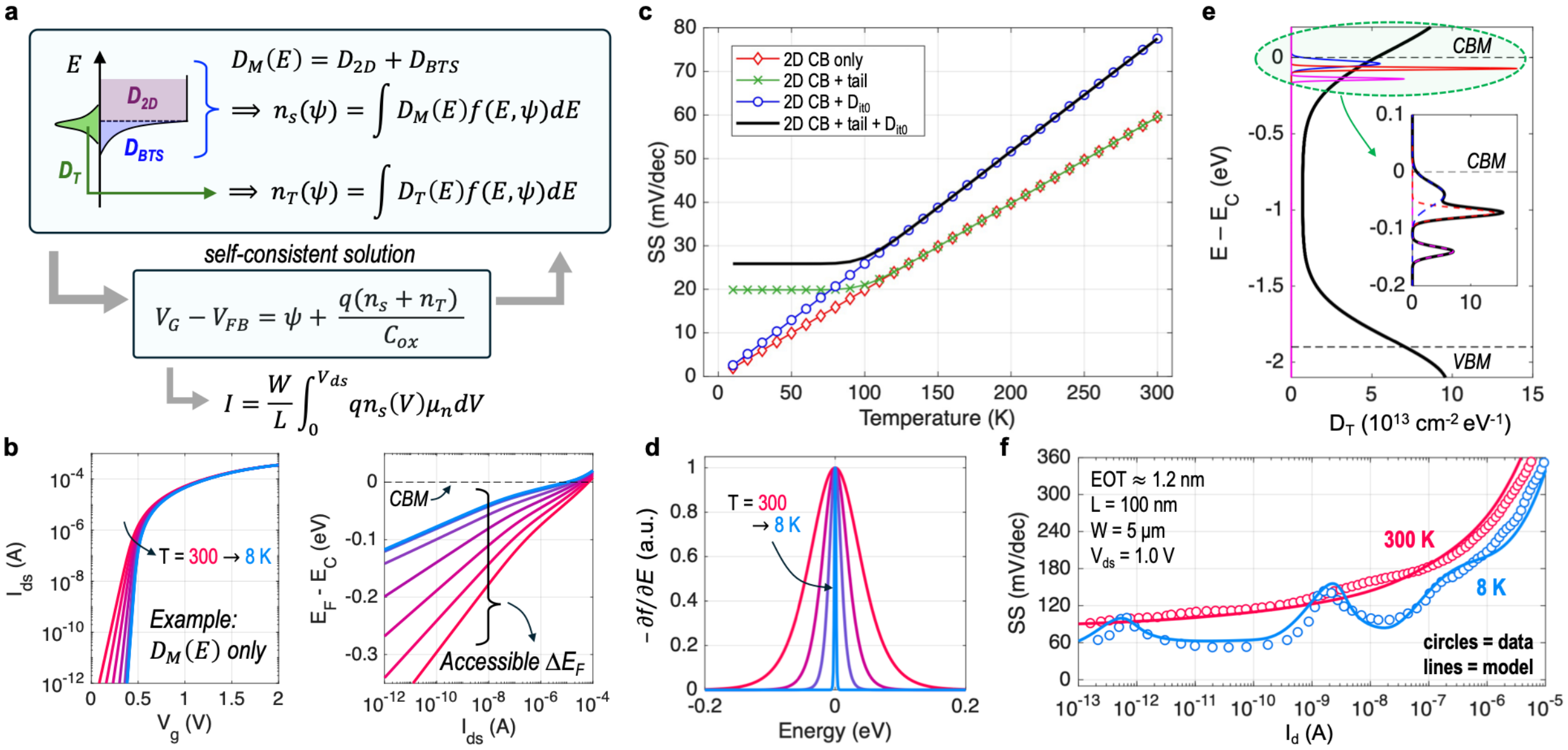

**Fig. 4. Energy-resolved defect-state response in cryogenic MoS2 FETs. (a)** Self-consistent electrostatic nd transport model for $MoS_2$ FETs that incorporates band-tail and localized defect states. **(b)** Calculated $I_d$ vs $V_g$ characteristics and corresponding ($E_F$-$E_C$), showing that band-tail states extend the Fermi-level range accessible through measurable subthreshold current at cryogenic temperatures. **(c)** SS versus temperature illustrating the isolated and combined effects of the 2D conduction-band DOS, band-tail states, and uniform defect states. Band tails produce a finite, temperature-independent contribution to SS that dominates at low temperatures, producing SS saturation, whereas a uniform defect-state distribution increases SS through electrostatic coupling, with its contribution diminishing as temperature is reduced. **(d)** Narrowing of the Fermi window ($-\partial f/\partial E$) from 300 K down to 8 K, providing progressively higher energy resolution of the defect-state distribution. **(e)** Energy-dependent defect distribution $D_T(E)$ including a background interface trap component (solid black line), as well as localized defect states (inset) with narrow gaussian distributions that peak near the conduction band minima. **(f)** Measured (symbols) and modeled (lines) SS vs $I_d$ for same device at 300 K and 8 K providing good qualitative agreement at both temperatures. Note that the model calculations at both temperatures incorporate the same band-tail and energy-dependent defect states shown in (e) to reproduce the emergence of the SS feature at cryogenic temperature.

## Cryogenic subthreshold spectroscopy of defect states

By combining the extended Fermi-level range enabled by band-tail transport with the increased energy resolution provided by cryogenic operation, we develop cryogenic subthreshold spectroscopy (CSS) to extract the energy-dependent defect-state response directly from transistor transfer characteristics (Fig. 5a).

High-resolution $I_d$-$V_g$ measurements are first used to determine the experimental subthreshold swing (denoted $SS_{exp}$). Our calibrated self-consistent electrostatic-transport model incorporating 2D conduction-band and band-tail DOS, but excluding localized defect states, provides a defect-free reference response (i.e., $SS_{ref}$), as well as the current-to-energy mapping, and the effective mobile DOS given by $dn_s/dE_F$. All model quantities are evaluated at each value of our experimental current, providing the reference quantities needed for the defect-state extraction. From the gate electrostatics and the ratio of the measured and reference SS responses (Supplementary Note 1), the effective defect-state distribution is obtained as

$$D_T^{\mathrm{eff}} = \left(\frac{C_{ox}}{q} + \frac{dn_s}{dE_F}\right)\left(\frac{SS_{\mathrm{exp}}}{SS_{\mathrm{ref}}} - 1\right).$$

We note that $D_T^{\mathrm{eff}}$ represents the underlying defect-state distribution averaged over the Fermi thermal window (i.e., $D_T^{\mathrm{eff}} = \int D_T(E)(-\partial f/\partial E)dE$). As the window narrows with decreasing temperature, $D_T^{\mathrm{eff}}$ increasingly approaches the local $D_T(E)$, providing higher energy resolution.

To maximize the experimentally accessible energy range and resolve fin structure in SS, we performed high-resolution, low-noise measurements of device transfer characteristics using dense gate-voltage sampling and extended the integration time (Methods). Figure 5b plots measurements at 300 K and at 7 K (20 cycles each), and the corresponding Id vs SS characteristics are shown in Figure 5c. These characteristics are smoother at 300 K but show clear and reproducible features at 7 K (i.e., kinks in $I_d$-$V_g$ and corresponding peaks in $I_d$-SS). While the position, magnitude, and number of these features vary among devices, their reproducibly repeated over repeated measurements of the same device indicate that these are not introduced by measurement noise. The substantially narrower thermal window at 7 K allows variations in the underlying defect-state distribution to be resolved in the subthreshold slope. At room temperature, these features are strongly averaged and remain experimentally unresolved.

Applying CSS to these measurements yields the energy-resolved defect-state spectra shown in Fig. 5d. The 300 K spectrum is smooth over energy, consistent with strong thermal averaging. However, the 7 K spectrum resolves multiple localized features as $E_F$ approaches the $MoS_2$ conduction-band edge. The extracted peak densities approach $10^{14}$ $cm^{-2}eV^{-1}$, but their narrow energy extent results in a substantially smaller integrated electrically active defect density of $N_T = \int D_T^{\mathrm{eff}}\, dE \approx 6 \times 10^{12}$ $cm^{-2}$. The extracted states may originate from (i) defects within $MoS_2$, (ii) defects at the $MoS_2/HfO_2$ interface, or (iii) within $HfO_2$, although their specific microscopic origins cannot be uniquely assigned from the electrical measurements alone[42]. Candidate defect states within the experimentally accessible energy range include polaronic[43,44] and oxygen-vacancy related defect states in $HfO_2$[45,46] and sulfur-vacancy related defect states in $MoS_2$ (Fig. 5d)[41], but further structural or spectroscopic characterization would be required for a definitive assignment. In this work, CSS transforms the cryogenic subthreshold response of the transistor itself into an energy-resolved probe of electrically active defects, providing access to defect energetics directly in functional scaled devices.

## Conclusion

We have investigated carrier transport and subthreshold behavior in monolayer $MoS_2$ FETs with scaled EOTs down to 1.2 nm from room temperature down to 7 K. Temperature-dependent TLM measurements reveal a strong dependence of channel mobility on carrier density and gate-dielectric scaling, consistent with enhanced screening of Coulomb scattering by both mobile carriers and the nearby gate. In the subthreshold regime, SS progressively deviates from conventional thermal scaling and approaches a finite cryogenic limit (i.e., saturates). Our self-consistent electrostatic-transport model attributes this saturation to disorder-induced band-tail states, which broaden the conduction-band edge and extend the experimentally accessible energy range traversed by the Fermi-level. In contrast, localized defect states primarily modify the channel electrostatics and produce distinct features in SS as their energetic distribution becomes increasingly resolved at low temperature.

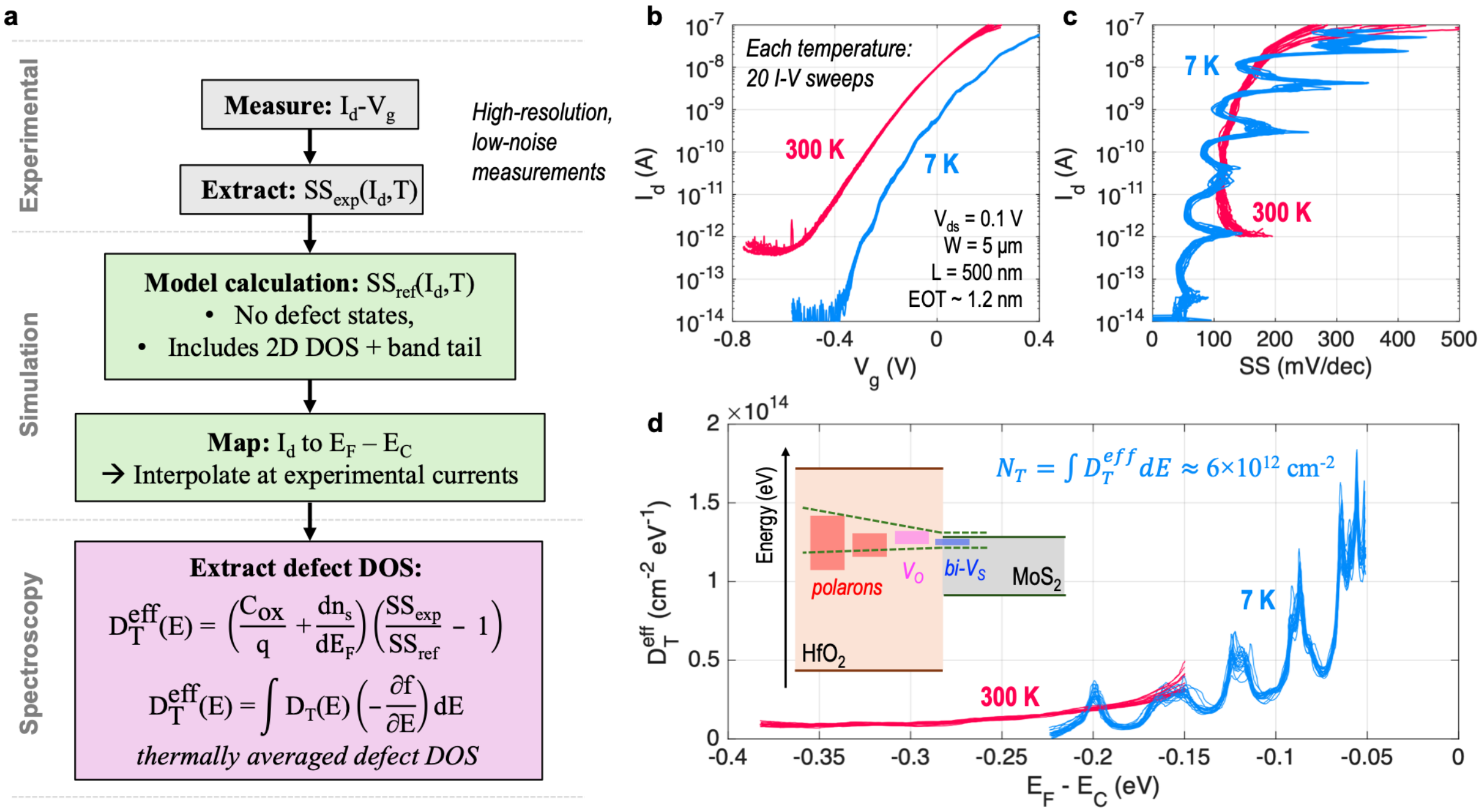

**Fig. 5. Cryogenic subthreshold-swing spectroscopy of defect states in monolayer $MoS_2$ with scaled EOT high-κ dielectrics.** **(a)** Spectroscopy workflow combining high-resolution, low-noise $I_d$-$V_g$ measurements with a self-consistent electrostatic and transport reference model incorporating the 2D conduction-band DOS and disorder-induced band-tail states. The model establishes the current-to-energy mapping ($I_d \rightarrow E_F – E_C$), and the reference SS response used to extract the thermally broadened effective defect-state distribution $D_T^{eff}(E_F,T)$. **(b)** High-resolution transfer characteristics of an EOT ≈ 1.2 nm device measured at 300 K and at 7 K using dense $V_g$ sampling and extended integration times, providing an extended experimentally accessible subthreshold current range and increased sensitivity to slower defect dynamics (see Methods). **(c)** Corresponding SS vs $I_d$, from twenty repeated measurements of the same device, showing the reproducible emergence of pronounced SS features at 7 K. **(d)** Extracted $D_T^{eff}$ vs ($E_F – E_C$) at 300 K and 7 K. At room temperature, thermal broadening produces a comparatively smooth defect response, whereas the narrowed Fermi window at 7 K resolves distinct energy-dependent features approaching the conduction band edge. Integration of the extracted spectrum yields an electrically active defect density of $N_t = \int D_T^{eff} dE \approx 6\times10^{12}$ $cm^{-2}$. The inset illustrates possible microscopic origins of the extracted states, including $HfO_2$ related defects and polaronic trapping, interfacial defects, and defects in $MoS_2$.

Building on this physical picture, we introduced cryogenic subthreshold spectroscopy (CSS), which combines the extended accessible energy range enabled by band-tail transport with the increased energy resolution provided by narrowing of the thermal window. By comparing high-resolution transfer measurements with a calibrated defect-free reference model, CSS maps the measured subthreshold response onto a thermally averaged, energy-resolved defect-state distribution. At 7 K, this approach resolves multiple defect features near the $MoS_2$ conduction-band edge that remain experimentally unresolved at room temperature, with an integrated electrically active defect density of approximately $6\times10^{12}$ $cm^{-2}$ over the accessible energy range. These results establish the cryogenic subthreshold response of a functional transistor as an electrical spectroscopy of its defect landscape, providing a route to connect defect energetics with the transport and electrostatics of scaled 2D devices.

## Acknowledgements

This work was supported in part by NIST (1699-02-26-N000612798). We acknowledge the use of facilities within the Eyring Materials Center at Arizona State University.